\documentclass[twocolumn]{aastex63}

\usepackage{amsmath}
\usepackage{enumerate}
\usepackage{bm}
\usepackage{tensor}
\usepackage{xcolor}

\newcommand{\vx}{\mathbf{x}}

\newcommand{\vk}{\mathbf{k}}
\newcommand{\vz}{\mathbf{z}}

\newcommand{\vecr}{\mathbf{r}}

\newcommand{\be}{\begin{equation}}
\newcommand{\ee}{\end{equation}}
\newcommand{\bey}{\begin{eqnarray}}
\newcommand{\eey}{\end{eqnarray}}

\newcommand{\ASIAA}{Institute of Astronomy and Astrophysics, Academia Sinica,
No. 1, Section 4, Roosevelt Road, Taipei 106319, Taiwan}
\newcommand{\IPMU}{Kavli IPMU (WPI), UTIAS, The University of Tokyo, Kashiwa, Chiba 277-8583, Japan}
\newcommand{\YITP}{Center for Gravitational Physics and Quantum Information, Yukawa Institute for Theoretical Physics,\\ Kyoto University, Kyoto 606-8502, Japan}
\newcommand{\LeCosPA}{Leung Center for Cosmology and Particle Astrophysics, National Taiwan University, Taipei 10617, Taiwan}
\newcommand{\APCTP}{Asia Pacific Center for Theoretical Physics (APCTP), Pohang 37673, Korea}
\newcommand{\POSTECH}{Department of Physics, Pohang University of Science and Technology, Pohang 37673, Korea}
\newcommand{\mpa}{Max-Planck-Institut f\"ur Astrophysik, Karl-Schwarzschild-Str. 1, 85748 Garching, Germany}
\newcommand{\origins}{Excellence Cluster ORIGINS, Boltzmannstr. 2, 85748 Garching, Germany}

\shorttitle{Okumura, Kurita \& Sasaki}
\shortauthors{Okumura, Kurita \& Sasaki}
\reportnum{YITP-26-199}

\begin{document}

\title{Probing Cosmic Parity Violation with Intrinsic Alignments of DESI DR1 Luminous Red Galaxies}

\author[0000-0002-8942-9772]{Teppei Okumura}
\affiliation{\ASIAA}
\affiliation{\IPMU}

\author[0000-0002-1259-8914]{Toshiki Kurita}
\affiliation{\mpa}
\affiliation{\origins}

\author[0000-0001-5924-0664]{Misao Sasaki}
\affiliation{\APCTP}
\affiliation{\IPMU}
\affiliation{\YITP}
\affiliation{\LeCosPA}
\affiliation{\POSTECH}
\email{Email: tokumura@asiaa.sinica.edu.tw}

\begin{abstract}
We present the first observational test of cosmic parity using the
intrinsic alignments of galaxies. For 1.06 million luminous red galaxies
at $0.4\leq z<1.1$, we combine spectroscopic redshifts from the first
data release (DR1) of the Dark Energy Spectroscopic Instrument (DESI)
with projected orientations from DR9 of the DESI Legacy
Imaging Surveys.
In the basis set by the projected pair axis, we correlate the $+$
component of the nearer galaxy with the $\times$ component of the farther one
and subtract the reverse combination to obtain the parity-odd shape
correlation, $\Xi^-=\xi^{+\times}-\xi^{\times+}$. Its dipole
and octupole probe different combinations of the power differences
between opposite helicities of the intrinsic shape field.
Both multipoles should vanish if parity is conserved. A joint test
against zero gives a chi-square of 7.98 for 16 nominal degrees of
freedom, providing no evidence for parity violation.
A uniform position-angle offset leaves $\Xi^-$ unchanged for every pair
but can mix the parity-even alignment signal into the sum
$\Xi^+=\xi^{+\times}+\xi^{\times+}$. The measured sum is consistent
with zero, showing no sign of such an offset.
For a parity-odd primordial trispectrum
generated by an inflationary $U(1)$ gauge field, a joint fit to the
dipole and octupole from galaxy orientations alone yields
a dipole amplitude of \mbox{$(3.63\pm6.07)\times10^{-5}$} ($1\sigma$)
at $100\,h^{-1}{\rm Mpc}$, consistent with zero.
Fixing the linear shape bias
at its best-fit value, we obtain a preliminary constraint on the
signed trispectrum amplitude, \mbox{$A_{\rm gauge}=(-0.14\pm1.82)\times10^5$}
($1\sigma$), assuming that galaxies follow the bias relation
calibrated on simulated halos.
\end{abstract}



\section{Introduction}\label{sec:intro}
In standard cosmology, the universe and its mirror image are
statistically indistinguishable. One test of parity comes from
cosmic microwave background (CMB) polarization, which hints at
isotropic cosmic birefringence
\citep{MinamiKomatsu:2020,EskiltKomatsu:2022,Eskilt:2026Birefringence}.
This uniform rotation of the polarization plane could arise from
photon coupling to an axion-like field that contributes to dark
matter or dark energy
\citep{Komatsu:2022Review,Nakatsuka:2022Birefringence}.
Ultraviolet polarimetry of radio galaxies also constrains birefringence
\citep{diSeregoAlighieri:2010}, while quasar proper motions probe
circular polarization of the stochastic gravitational-wave background
\citep{Jaraba:2025Astrometry}.
In some inflationary models, a rolling axion-like field produces
primordial gravitational waves (GWs) with unequal amplitudes for left- and right-handed helicities \citep{Lue:1999,Sorbo:2011}.

Galaxy clustering offers a complementary test of parity in the
initial conditions for structure formation. Primordial density
fluctuations can have a parity-odd three-point function in the
presence of a preferred direction \citep{Dimopoulos:2009Anisotropy}.
Their four-point function can carry a parity-odd signal even under
statistical isotropy
\citep{JeongKamionkowski:2012Fossils,Shiraishi:2016Trispectrum}.
A helical $U(1)$ gauge field during inflation
\citep{CapriniSorbo:2014,Bartolo:2015Gauge} can generate a parity-odd
trispectrum of the kind sought in the CMB \citep{PhilcoxShiraishi:2024}
and in galaxy surveys.
Four galaxies can form a tetrahedron distinguishable from its mirror
image, making the galaxy four-point function sensitive to parity
\citep{Cahn:2023Parity,Jamieson:2024POP,ZhuPen:2025}.
The parity-odd signal reported in the Baryon Oscillation
Spectroscopic Survey (BOSS) of the Sloan Digital Sky Survey (SDSS)
\citep{Philcox:2022BOSS,Hou:2023BOSS} may reflect greater variation
across sky regions than mock catalogs predict \citep{Krolewski:2024}.
Searches using luminous red galaxies (LRGs) from the Dark Energy
Spectroscopic Instrument (DESI) and the Ly$\alpha$ forest found
no significant signal after examining how the results depended
on the covariance estimate \citep{Hou:2026DESI,Adari:2024}.

A parity test based on positions alone requires at least four galaxies,
but if we also measure properties such as spin or shape, we can look for
a preferred chirality in two-point correlations. 
Galaxy spins can trace primordial vector perturbations \citep{Yu:2020Spin}. 
In simulations, halo spins retain part of an initial asymmetry between left- and right-handed modes \citep{Shim:2024}.
\citet{Motloch:2022Spin} compared the spins of
SDSS spiral galaxies with the left- and right-handed components of a
reconstructed spin field and found no significant preference for either.
Peculiar velocities probe parity through the bispectrum of two density
fields and one density-weighted velocity field \citep{Yap:2026}.
For intrinsic galaxy shapes, parity violation can
produce a nonzero $EB$ cross-power spectrum $P^{\mathrm{EB}}$
\citep{Biagetti:2020,Akitsu:2023,Okumura:2024PV,Philcox:2024,Chisari:2025Review,Kurita:2026PV,Mikura:2026}.

We present the first observational test of cosmic parity using the
intrinsic alignments of LRGs at $0.4\leq z<1.1$ from the first DESI data release (DR1)
\citep{DESI:DR1}.
We measure the $+$ and $\times$ shape components of paired galaxies.
With the nearer galaxy listed first, the difference
$\xi^{+\times}-\xi^{\times+}$ changes sign under a mirror reflection.
Its dipole and octupole are both consistent with zero.
The sum of the two correlations shows no evidence for a uniform offset
in the measured galaxy position angles.
As an illustration, we use the measured dipole and octupole
to place a preliminary constraint on the trispectrum amplitude
$A_{\rm gauge}$ in the $U(1)$ model.


\section{Galaxy shape correlations}\label{sec:method}

\subsection{Correlation multipoles in the pair frame}
\label{sec:pv-hankel}

In a local orthonormal sky basis, the projected ellipticity at $\vx$ is
$\gamma(\vx)=\gamma_1+i\gamma_2=\epsilon e^{2i\beta}$,
with amplitude $\epsilon$ and major-axis position angle $\beta$.
A companion at $\vx'$ defines a projected pair axis at position angle
$\phi_r(\vx;\vx')$. The $+$ and $\times$ components measure ellipticity
along and at $45^\circ$ to this axis, respectively
\citep{Heavens:2000,Okumura:2019,Kurita:2022},
\begin{equation}
 \gamma_r(\vx;\vx')\equiv\gamma_+(\vx;\vx')+i\gamma_\times(\vx;\vx')
 =e^{-2i\phi_r}\gamma(\vx).
 \label{eq:pv-basis}
\end{equation}
For a pair with separation $\vecr=\vx_2-\vx_1$, the shape--shape correlations (which we call the II correlations) are
\begin{equation*}
 \xi^{ab}(\vecr)
   =\langle\gamma_a(\vx_1;\vx_2)\gamma_b(\vx_2;\vx_1)\rangle,
\end{equation*}
where $a,b\in\{+,\times\}$. Standard intrinsic alignment (IA) analyses use
$\xi^\pm\equiv\xi^{++}\pm\xi^{\times\times}$
\citep{Okumura:2020}.

In the plane-parallel approximation, we take the three-dimensional Fourier
transform of $\gamma(\vx)$ in a fixed sky basis perpendicular to the line
of sight (LOS) $\hat{\vz}$. For $k_\perp>0$, rotating this basis through the azimuth
$\phi_k$ of the projected wavevector $\vk_\perp$ gives the $E$ and $B$ modes,
\begin{align}
& E(\vk)+iB(\vk)=e^{-2i\phi_k}\gamma(\vk),\nonumber\\
 &\gamma(\vk)\equiv\int d^3x\,e^{-i\vk\cdot\vx}\gamma(\vx)
                  =\gamma_1(\vk)+i\gamma_2(\vk).
 \label{eq:fourier-eb}
\end{align}

For $X,Y\in\{E,B\}$, we define the power spectrum by
$\langle X(\vk)Y^*(\vk')\rangle=(2\pi)^3\delta_D(\vk-\vk')P^{XY}(\vk)$.
By axial symmetry, $P^{XY}$ depends only on $k=|\vk|$ and
$\mu_{\vk}=\hat{\vk}\cdot\hat{\vz}$. Its associated Legendre expansion is
\begin{equation}
 P^{XY}_{\ell,m}(k)
   =\frac{2\ell+1}{2}\int_{-1}^1 d\mu_{\vk}\,
       \Theta_\ell^m(\mu_{\vk})P^{XY}(k,\mu_{\vk}),
 \label{eq:pv-spectral-proj}
\end{equation}
where we normalize the associated Legendre functions as
$\Theta_\ell^m\equiv[(\ell-m)!/(\ell+m)!]^{1/2}\mathcal L_\ell^m$,
so that $\int_{-1}^1 d\mu\,\Theta_\ell^m(\mu)\Theta_{\ell'}^m(\mu)
=2\delta_{\ell\ell'}/(2\ell+1)$.
For $m=0$, $\Theta_\ell^0=\mathcal L_\ell$ is the ordinary Legendre
polynomial, and $P^{XY}_{\ell,0}\equiv P^{XY}_\ell$.
We use $m=4$ for the spin-four II terms
\citep{Kurita:2022,Okumura:2024RSD,Okumura:2026IA}.\footnote{The associated
Legendre function $\Theta_\ell^4$ is related to the spin-weighted spherical
harmonic with $s=4$ and $m=0$ by
$\Theta_\ell^4(\cos\theta)=\sqrt{4\pi/(2\ell+1)}\,{}_4Y_{\ell 0}(\theta,\phi)$
\citep{Zaldarriaga:1997}.}

At fixed separation $r$, we project $\xi(r,\mu_{\vecr})$ onto the same
basis in $\mu_{\vecr}=\hat{\vecr}\cdot\hat{\vz}$. For catalog pairs the
LOS points toward the pair midpoint, so $\mu_{\vecr}>0$ when galaxy 2
is farther from the observer.
We define the inverse spherical Hankel transform as
$ \mathcal H^{-1}_\ell[f](r)\equiv(-i)^\ell\int_0^\infty
       \frac{k^2dk}{2\pi^2}\,j_\ell(kr)f(k)$.
Thus $\xi^+$ and $\xi^-$ probe the sum and difference of the $E$- and $B$-mode
auto-spectra, respectively \citep{Crittenden:2002},
\begin{align}
 \xi^+_\ell(r)
   &=\mathcal H^{-1}_\ell\!\left[P^{\mathrm{EE}}_\ell(k)+P^{\mathrm{BB}}_\ell(k)\right],\nonumber\\
 \xi^-_{\ell,4}(r)
   &=\mathcal H^{-1}_\ell\!\left[P^{\mathrm{EE}}_{\ell,4}(k)-P^{\mathrm{BB}}_{\ell,4}(k)\right].
 \label{eq:even-multipoles-ii}
\end{align}


\subsection{Parity-odd correlations}

Reflection in the plane containing the pair separation $\vecr$ and the
LOS leaves both galaxies in place. It preserves the $+$ ellipticity
component and reverses the $\times$ component. The cross-correlations of the $+$
and $\times$ components, $\xi^{+\times}$ and $\xi^{\times+}$, therefore
change sign.
Both vanish for a statistically isotropic, parity-invariant galaxy
population if the sample selection respects this reflection
\citep{Schneider:2003}.

For a homogeneous shape field, exchanging the galaxies in a pair gives
$\xi^{ab}(\vecr)=\xi^{ba}(-\vecr)$. Since rotational symmetry about the LOS removes
the dependence on the azimuth of $\vecr$, the two orderings are
related by $\mu_{\vecr}\to-\mu_{\vecr}$,
\begin{equation}
 \begin{aligned}
 \xi^{+\times}(r,\mu_{\vecr})&=\xi^{\times+}(r,-\mu_{\vecr}),\\
 \Xi^\pm(r,\mu_{\vecr})&\equiv \xi^{+\times}\pm\xi^{\times+}
                  =\pm\Xi^\pm(r,-\mu_{\vecr}).
 \end{aligned}
 \label{eq:pv-delta}
\end{equation}
Pair exchange thus restricts $\Xi^+$ to even $\ell$ and $\Xi^-$ to odd
$\ell$, regardless of whether parity is violated.
The corresponding II multipoles are given by
\begin{equation}
 \begin{aligned}
 \Xi^-_\ell(r)
   &=\mathcal H^{-1}_\ell\!\left[P^{\mathrm{EB}}_\ell(k)-P^{\mathrm{BE}}_\ell(k)\right],\\
 \Xi^+_{\ell,4}(r)
   &=\mathcal H^{-1}_\ell\!\left[P^{\mathrm{EB}}_{\ell,4}(k)+P^{\mathrm{BE}}_{\ell,4}(k)\right].
 \end{aligned}
 \label{eq:pv-multipoles-ii}
\end{equation}
Since $P^{\mathrm{BE}}=(P^{\mathrm{EB}})^*$, $\Xi^-_\ell$ probes the
imaginary part of the $EB$ cross-spectrum and $\Xi^+_{\ell,4}$
its real part. We use $\Xi^-_\ell$ to test for parity violation and the
even multipoles of $\Xi^+$ to test the
position-angle calibration (Section~\ref{sec:pv-nulls}).


\section{Parity tests with galaxy shapes}
\label{sec:parity-tests}

In Section~\ref{sec:pv-helicity}, we show how unequal power in opposite
helicities of the intrinsic shape field can produce a dipole and an octupole
in $\Xi^-\equiv\xi^{+\times}-\xi^{\times+}$.
In Section~\ref{sec:pv-nulls}, we show why $\Xi^+\equiv\xi^{+\times}+\xi^{\times+}$
vanishes in this model even for nonzero $\Xi^-$ and how a uniform
position-angle offset mixes $\xi^-$ into $\Xi^+$ while leaving $\Xi^-$ unchanged.

\subsection{Helicity dependence of the odd multipoles}
\label{sec:pv-helicity}

To determine which odd multipoles of $\Xi^-$ can arise from parity violation,
we model intrinsic galaxy shapes at redshift $z$ as a 
symmetric trace-free polar tensor field $S_{ij}(\vx,z)$. Assuming
statistical homogeneity and isotropy, the trace-free projection of $S_{ij}$
onto the sky plane is
\begin{equation}
 \gamma_{ij}=\left(p_i{}^k p_j{}^l-\frac12p_{ij}p^{kl}\right)S_{kl},
 \label{eq:screen_projection}
\end{equation}
where $p_{ij}=\delta_{ij}-\hat z_i\hat z_j$ projects onto the plane
perpendicular to the LOS $\hat{\vz}$.
In the orthonormal sky basis, the ellipticity
components are $\gamma_1=\gamma_{11}-\gamma_{22}$ and $\gamma_2=2\gamma_{12}$
\citep{Kamionkowski:1998,SchneiderLombardi:2003,Okumura:2024RSD}.

To evaluate the $EB$ spectrum in Eq.~\eqref{eq:pv-multipoles-ii}, we
expand $S_{ij}(\vk)$ in an orthonormal basis of helicity tensors about
$\hat{\vk}$, with coefficients $S_\lambda(\vk)$ for $\lambda=0,\pm1,\pm2$
\citep{Vlah:2020,Vlah:2021}. In the right-handed triad
$(\bm e_\theta,\bm e_\varphi,\hat{\vk})$, $\bm e_\theta+i\bm e_\varphi$
defines positive helicity. 
We define their power spectra
$P_\lambda(k)$ by
\begin{equation}
 \langle S_\lambda(\vk)S_{\lambda'}^*(\vk')\rangle
 =(2\pi)^3\delta_D(\vk-\vk')\delta_{\lambda\lambda'}P_\lambda(k).
 \label{eq:helicity_covariance}
\end{equation}
For $\lambda=1,2$, we define the sum and difference of the power spectra
of opposite helicities,\footnote{In the notation of \citet{Kurita:2026PV},
$\mathcal P_\lambda^\pm=2P_\pm^{(\lambda)}$.}
\begin{equation}
 \mathcal P_\lambda^\pm(k)\equiv P_{+\lambda}(k)\pm P_{-\lambda}(k).
 \label{eq:helicity_asymmetry}
\end{equation}
Since $P_{\pm\lambda}\geq0$,
$|\mathcal P_\lambda^-|\leq\mathcal P_\lambda^+$.
Both $P_0$ and $\mathcal P_\lambda^+$ are parity even, while
$\mathcal P_\lambda^-$ is parity odd
\citep{Philcox:2024,Kurita:2026PV}.

With the first sky axis along $\vk_\perp$ ($\phi_k=0$),
Eqs.~\eqref{eq:fourier-eb} and \eqref{eq:screen_projection} give
$E=S_{11}-S_{22}$ and $B=2S_{12}$. Reflection in the plane containing
$\vk$ and the LOS interchanges the two helicities, leaving $E$ unchanged
and reversing the sign of $B$. The two helicity powers therefore enter
$P^{\mathrm{EB}}$ only through their difference $\mathcal P_\lambda^-$.
In our conventions, the $\langle EB^*\rangle$ ordering gives
\begin{gather}
 P^{\mathrm{EB}}(k,\mu_{\vk})=-P^{\mathrm{BE}}(k,\mu_{\vk})=-i\,\mathcal A(k,\mu_{\vk}),
 \label{eq:all_projected_spectra}\\
 \mathcal A=\mu_{\vk}(1-\mu_{\vk}^2)\mathcal P_1^-(k)
           +\tfrac12\mu_{\vk}(1+\mu_{\vk}^2)\mathcal P_2^-(k).
 \label{eq:A_helicity}
\end{gather}
Since $\mathcal A$ is a real linear combination of $\mu_{\vk}$ and
$\mu_{\vk}^3$, only the dipole and octupole can contribute.
Using the normalization of Eq.~\eqref{eq:pv-spectral-proj}, we obtain
\begin{align}
 \mathcal A(k,\mu_{\vk})&=\mathcal A_1(k)\mathcal L_1(\mu_{\vk})
                   +\mathcal A_3(k)\mathcal L_3(\mu_{\vk}),\nonumber\\
 \mathcal A_1(k)&=\tfrac25\bigl[\mathcal P_1^-(k)+2\mathcal P_2^-(k)\bigr],\nonumber\\
 \mathcal A_3(k)&=\tfrac15\bigl[\mathcal P_2^-(k)-2\mathcal P_1^-(k)\bigr].
 \label{eq:odd_multipoles}
\end{align}
Although projection reduces the number of observable shape
components, the dipole and octupole together allow us to distinguish
the two helicity asymmetries of the three-dimensional shape field.
Equation~\eqref{eq:pv-multipoles-ii} then gives the configuration-space multipoles with $\ell=1,3$,
\begin{equation}
 \Xi^-_\ell(r)=-2i\mathcal H^{-1}_\ell\!\left[\mathcal A_\ell(k)\right](r).
 \label{eq:pv-helicity-hankel}
\end{equation}
The corresponding Fourier-space dipole and octupole follow from the
$EB$ spectrum in \citet{Kurita:2026PV}.
The prefactor $-2i(-i)^\ell$ in the radial integral
(Eq.~\eqref{eq:pv-helicity-hankel}) equals $-2$
for the dipole and $+2$ for the octupole.
We use these two multipoles as our primary parity tests. Nonlinear
redshift-space distortions can
modify the angular dependence of the observed signal
\citep{Matsubara:2024RSD,Okumura:2024RSD,Taruya:2025RSD,Akitsu:2026,Kurita:2026RSD}.

To illustrate how these multipoles probe a parity-odd primordial
trispectrum, we adopt the large-scale prediction for the inflationary $U(1)$ model \citep{Shiraishi:2016Trispectrum,Kurita:2026PV}:
\begin{equation}
 P_-^{(\lambda)}(k)=A_{\rm gauge}B_\lambda P_\phi(k),\qquad
 B_\lambda\equiv\left[b_-^{(\lambda)}\right]^2,
 \label{eq:gauge-power}
\end{equation}
where $A_{\rm gauge}$ is the signed trispectrum amplitude,
$b_-^{(\lambda)}$ the shape bias for helicity $\lambda$, and
$P_\phi(k)\propto k^{n_s-4}$ the primordial power spectrum
with scalar spectral index $n_s$.
Adopting $R\equiv B_2/B_1=2.70$ from their halo simulations leaves
one free amplitude, $A_{\rm gauge}B_1$.
Equations~\eqref{eq:odd_multipoles} and \eqref{eq:pv-helicity-hankel}
then give
\begin{equation}
 \begin{aligned}
 \Xi^-_1(r)&=D_*(r/r_*)^{1-n_s},\\
 \Xi^-_3(r)&=-\frac{R-2}{2(1+2R)}
                 \frac{n_s}{5-n_s}\,\Xi^-_1(r),
 \end{aligned}
 \label{eq:odd-template}
\end{equation}
where $D_*\equiv\Xi^-_1(r_*)$ at the pivot scale
$r_*=100\,h^{-1}{\rm Mpc}$.
Here we have used the recurrence relations of spherical Bessel
functions and integration by parts to obtain
$\int_0^\infty dx\,x^{n_s-2}j_3(x)\,\big/\,\int_0^\infty dx\,x^{n_s-2}j_1(x)
=n_s/(5-n_s)$.
The two helicities add in the dipole
but nearly cancel in the octupole. For $n_s=0.965$, the radial
integrals further suppress the octupole, giving
$\Xi^-_3/\Xi^-_1=-0.0131$.

\subsection{Null tests for position-angle offsets}
\label{sec:pv-nulls}

Measurements of galaxy shapes and their correlations use cross-correlations of the $+$ and $\times$ components
as null tests \citep{Okumura:2009II}.
In the model of Section~\ref{sec:pv-helicity}, the sum
$P^{\mathrm{EB}}+P^{\mathrm{BE}}$ vanishes, giving
$\Xi^+_{\ell,4}=0$ even for nonzero $\Xi^-_\ell$
(Eq.~\eqref{eq:pv-multipoles-ii}).

A uniform offset $\alpha=\beta_{\rm obs}-\beta$ in the measured position
angles multiplies each pair-frame ellipticity by $e^{2i\alpha}$, since
the galaxy positions fix the pair axis (Eq.~\eqref{eq:pv-basis}).
For the two pair-frame ellipticities $\gamma_{r,1}$ and $\gamma_{r,2}$,
$\xi^-+i\Xi^+=\langle\gamma_{r,1}\gamma_{r,2}\rangle$ acquires a factor
$e^{4i\alpha}$, while the phases cancel in
$\xi^+-i\Xi^-=\langle\gamma_{r,1}\gamma_{r,2}^*\rangle$ for each pair
\citep{SchneiderLombardi:2003}. The observed correlations are
\begin{equation}
 \begin{aligned}
 \Xi^{+,\mathrm{obs}}(\vecr)&=\cos(4\alpha)\Xi^+(\vecr)+\sin(4\alpha)\xi^-(\vecr),\\
 \Xi^{-,\mathrm{obs}}(\vecr)&=\Xi^-(\vecr).
 \end{aligned}
 \label{eq:pv-rotation}
\end{equation}
A uniform position-angle offset therefore cannot mimic
parity violation in $\Xi^-$.
The $\times$ component of the density--shape (GI) correlation,
$\xi^{\mathrm{g}\times}$, provides a complementary null test for such
an offset (Appendix~\ref{app:gi-nulls}).

\section{Data}
\label{sec:data}

\subsection{DESI galaxy sample}
\label{sec:shape-sample}

Our parent sample comprises 2,138,627 LRGs at $0.4\leq z<1.1$ in the North
and South Galactic Caps (NGC and SGC), drawn from the DESI DR1 clustering
catalogs \citep{DESI:DR1,Zhou:2023LRG,DESI:2025Samples}.\footnote{\url{https://data.desi.lbl.gov/public/dr1/survey/catalogs/dr1/LSS/iron/LSScats/v1.5/}}
We use galaxy shapes measured with \textit{Tractor} in the DESI Legacy Imaging
Surveys DR9 \citep{Dey:2019Legacy}, as in the BOSS analyses of
\citet{Xu:2023GIBAO} and
\citet{Okumura:2025II,Okumura:2026IA}. We match the LRGs in the parent sample
to the DESI DR1 Stellar Mass and Emission Line catalog (v1.0) by \texttt{TARGETID}.\footnote{\url{https://data.desi.lbl.gov/doc/releases/dr1/vac/stellar-mass-emline/}}
The shape sample comprises 1,061,067 LRGs with a measured minor-to-major axis
ratio $q\leq0.90$ and S\'ersic index $n\geq2$.
For the primary parity test and the position-angle checks, we
set $\epsilon=1$, so that $\gamma=e^{2i\beta}$
\citep{OkumuraTaruya:2023}.

We use the accompanying DESI DR1 LRG random catalog to account for the
survey geometry. The catalog contains at least 50 random points
per LRG in the parent sample. We weight galaxies in the shape
sample and random points by the DESI selection weight $w_{\rm c}$
(\texttt{WEIGHT}) alone. This weight corrects for
fiber-assignment incompleteness, imaging-dependent variations in target
density, and redshift failures. It is normalized by the mean completeness
weight at fixed tile coverage \citep{Ross:2025LSS}.

\subsection{Correlation estimators and covariance}
\label{sec:estimators}

Our primary statistic is the antisymmetric II correlation $\Xi^-$,
which probes parity violation. We use $\xi^\pm$ to characterize the
parity-even II signal and $\Xi^+$ to test for position-angle offsets.
We estimate these correlations separately in the NGC
and SGC using weighted pair counts
\citep{OkumuraTaruya:2023,Okumura:2025II}:
\begin{equation}
 \begin{aligned}
 \xi^{\pm}(r,\mu_{\vecr})
   &=\frac{S^+S^+\pm S^\times S^\times}{R_{\rm s}R_{\rm s}},\\
 \Xi^{\pm}(r,\mu_{\vecr})
   &=\frac{S^+S^\times\pm S^\times S^+}{R_{\rm s}R_{\rm s}}.
 \end{aligned}
 \label{eq:pv-estimators}
\end{equation}
We count each pair once, labeling the nearer galaxy $i$ and
the farther galaxy $j$ so that $z_i<z_j$. Exchanging the galaxies
leaves $\xi^\pm$ and $\Xi^+$ unchanged but reverses the sign of
$\Xi^-$. 
In each $(r,|\mu_{\vecr}|)$ bin, $S^aS^b$ is the sum of
$w_iw_j\gamma_{a,i}\gamma_{b,j}$ divided by the total pair weight
$W_{SS}=\sum_{p<q}w_pw_q$ of the full shape sample.
We measure each ellipticity relative to the projected direction to
its companion.
All four estimators use the same normalized pair count
$R_{\rm s}R_{\rm s}$ from the shape random catalog, including both
signs of $\mu_{\vecr}$. 

For each correlation $X$, its multipole decomposition is given by 
\begin{equation}
 X_{\ell,m}(r)=(2\ell+1)\Delta\mu_{\vecr}\sum_b
       \Theta_\ell^m(\mu_{\vecr,b})X(r,\mu_{\vecr,b}).
 \label{eq:pv-odd-proj}
\end{equation}
The bins span $0\leq\mu_{\vecr}\leq1$ with $\Delta\mu_{\vecr}=1/40$.
For $m=0$, we measure $\ell=0,2$ for $\xi^+$ and $\ell=1,3$ for $\Xi^-$.
For $\xi^-$ and $\Xi^+$ we use $(\ell,m)=(4,4)$.

\begin{figure}[tb]
 \centering
 \includegraphics[width=.94\columnwidth]{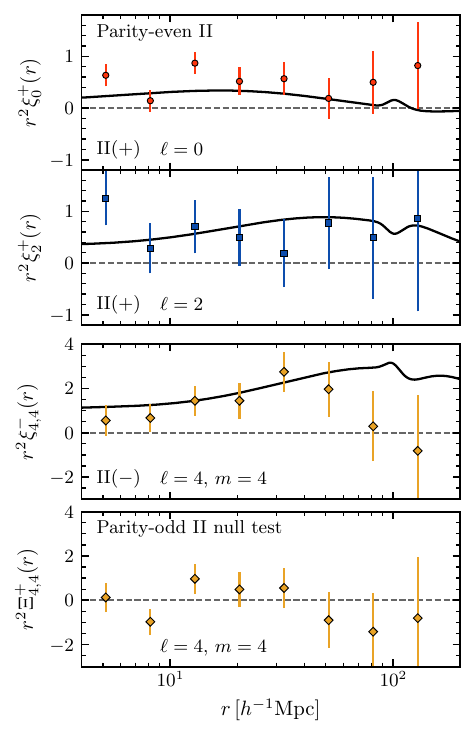}
 \caption{The II correlations of DESI DR1 LRGs. The first two
 panels show the monopole and quadrupole of
 $\xi^+=\xi^{++}+\xi^{\times\times}$, respectively.
 The third panel shows the $m=4$ hexadecapole of
 $\xi^-=\xi^{++}-\xi^{\times\times}$.
 The solid curves show the joint best fit of the nonlinear redshift-space
 IA model to these three parity-even multipoles.
 The bottom panel shows the $m=4$ hexadecapole of
 $\Xi^+=\xi^{+\times}+\xi^{\times+}$, a null test for a uniform
 position-angle offset.
 Error bars show $1\sigma$ jackknife uncertainties.}
 \label{fig:lrg_even}
\end{figure}

We estimate the covariance by jackknife resampling.
Because shot noise dominates the
IA measurements, we expect the jackknife covariance to give reliable
uncertainties even on large scales \citep{Mandelbaum:2006IA,Okumura:2025II}.
We combine the measurements from the two caps using inverse-variance
weights for each radial bin and multipole, propagating the full
jackknife covariance matrices through this weighted average.

\section{Results}

The upper three panels of Figure~\ref{fig:lrg_even} show the parity-even II signal in our LRG
sample for comparison with the parity-odd multipoles.
For reference, the solid curves show the joint best fit of the nonlinear
redshift-space IA model \citep{Okumura:2024RSD} to $\xi^+_0$, $\xi^+_2$,
and $\xi^-_{4,4}$.
We compute the nonlinear matter power spectrum with \textsc{class} and
\textsc{halofit} \citep{Blas:2011CLASS,Smith:2003Halofit,Takahashi:2012Halofit}
with $\Omega_{\rm m}=0.315$, $\Omega_{\rm b}=0.0492$, and
$\sigma_8(0)=0.825$ fixed.

We compare the measured multipoles $\bm d$ with the model
predictions $\bm m$ using
\begin{equation}
 \chi^2(\bm m)=(\bm d-\bm m)^{\mathsf T}C^{-1}(\bm d-\bm m),
 \label{eq:chi2}
\end{equation}
where $C$ is the full jackknife covariance of the selected
radial bins and multipoles.
If parity is conserved and observational systematics are absent, the
expectation values of $\Xi^+$ and $\Xi^-$ vanish.
Following \citet{Adari:2024}, we test this null
hypothesis using $\chi^2_{\rm null}\equiv\chi^2(\bm{0})$.
For Gaussian errors and a known covariance, $\chi^2_{\rm null}$ follows
a $\chi^2$ distribution under the null hypothesis, with one degree of
freedom per element of $\bm d$. 
For the odd multipoles of $\Xi^-$, a value far in the upper tail of the
null distribution would be evidence for parity violation if observational
systematics could be ruled out.
Table~\ref{tab:null-tests} reports the individual and joint results.


\begin{deluxetable}{llrrr}[tb]
 \tablecaption{Null Tests for the II Multipoles\label{tab:null-tests}}
 \tablewidth{\columnwidth}
 \tablehead{
  \colhead{Figure} & \colhead{Multipoles} &
  \colhead{$\chi^2_{\rm null}$} & \colhead{$\nu$} &
  \colhead{$\chi^2_{\rm null}/\nu$}
 }
 \startdata
 \ref{fig:lrg_even} & $\Xi^+_{4,4}$ & 6.61 & 8 & 0.827 \\[3pt]
 \ref{fig:lrg_odd} & $\Xi^-_1$ & 2.66 & 8 & 0.333 \\
 & $\Xi^-_3$ & 5.10 & 8 & 0.637 \\
 & $\Xi^-_1,\ \Xi^-_3$ (joint) & 7.98 & 16 & 0.499
 \enddata
 \tablecomments{Each test uses the full jackknife covariance across radial
 bins and multipoles. The nominal number of degrees of freedom $\nu$ is
 the total number of measurements in each row.}
\end{deluxetable}

\subsection{Test of position-angle calibration}
\label{sec:results_null}

The bottom panel of Figure~\ref{fig:lrg_even} shows
$\Xi^+_{4,4}$, our null test for a uniform offset $\alpha$ in the
measured position angles. Such an offset would mix the
parity-even signal $\xi^-_{4,4}$ in the third panel into
$\Xi^+_{4,4}$ with a coefficient of $\sin(4\alpha)$
(Eq.~\eqref{eq:pv-rotation}).\footnote{To check the pair-counting
code, we added $\alpha=22.5^\circ$ to every position angle
($4\alpha=90^\circ$). In all eight radial bins, the rotated
$\Xi^+_{4,4}$ matched the original $\xi^-_{4,4}$ to numerical precision,
and $\Xi^-_1$ and $\Xi^-_3$ remained unchanged.}
The measured $\Xi^+_{4,4}$ is consistent with zero
($\chi^2_{\rm null}=6.61$ for eight radial bins), giving no evidence for such an offset.

\subsection{Parity-odd II multipoles}
\label{sec:results_odd}

\begin{figure}[tb]
 \centering
 \includegraphics[width=.94\columnwidth]{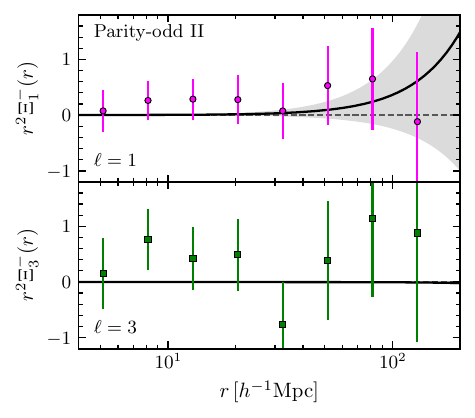}
 \caption{Parity-odd II multipoles of DESI DR1 LRGs. The upper and lower
 panels show the dipole $\Xi^-_1$ and octupole $\Xi^-_3$ of the
 antisymmetric correlation $\Xi^-=\xi^{+\times}-\xi^{\times+}$,
 respectively. The solid curves show the joint best fit of the
 $U(1)$ model, and the shaded bands show its $1\sigma$ uncertainty.}
 \label{fig:lrg_odd}
\end{figure}

Figure~\ref{fig:lrg_odd} shows the dipole ($\ell=1$) and octupole ($\ell=3$)
of the antisymmetric II correlation,  $\Xi^-_\ell=\xi^{+\times}_\ell-\xi^{\times+}_\ell$, as functions of pair separation.
The measured dipole is positive in all but the outermost bin.
The octupole shows a similar tendency, although its uncertainties are
larger. As Table~\ref{tab:null-tests} shows, both multipoles are
consistent with zero when tested separately. We reach the same conclusion
when we include the covariance between them, obtaining
$\chi^2_{\rm null}=7.98$ for the 16 measurements combined.
A uniform position-angle offset cancels in $\Xi^-$ for each pair,
but an offset that varies with redshift need not cancel.

We fit the $U(1)$ template (Eq.~\eqref{eq:odd-template}) to
the multipoles measured from galaxy orientations by minimizing
Eq.~\eqref{eq:chi2} over $D_*$. Table~\ref{tab:odd-fits} reports
the results for the dipole alone and for both multipoles over
eight radial bins with centers from 5.1 to $129.2\,h^{-1}{\rm Mpc}$.
The joint fit (Figure~\ref{fig:lrg_odd}) gives
$D_*=(3.63\pm6.07)\times10^{-5}$, consistent with zero.
Allowing $D_*$ to vary improves the joint fit by only
$\Delta\chi^2=0.36$ relative to the null hypothesis.


At fixed $R$, the odd multipoles constrain only the product
$A_{\rm gauge}B_1$ (Eq.~\eqref{eq:gauge-power}). To break this
degeneracy, we infer $B_1$ from the linear shape bias $b_K$,
assuming that the halo bias relation of \citet{Kurita:2026PV}
applies to galaxies. Because their halo shape tensors retain
information about axis ratios, we remeasure the even and odd II
multipoles for the same galaxies using the measured axis ratios
$q$ to set $\epsilon=(1-q)/(1+q)$ instead of $\epsilon=1$.
We determine $b_K$ by fitting the model of Figure~\ref{fig:lrg_even}
to the even multipoles.
The posterior median is $b_K=-0.0408^{+0.0068}_{-0.0062}$
(68\% C.~L.),
and the best-fit value is $b_K=-0.0407$.
Assuming unit shear response and the same handedness as
\citet{Kurita:2026PV}, we use their fit for halo shapes defined
by the reduced inertia tensor,
\begin{equation}
 B_1=2.25(b_K^{\rm 3D})^2+23.38(b_K^{\rm 3D})^4,\quad B_2=2.70 B_1,
 \label{eq:halo-bias}
\end{equation}
where $b_K^{\rm 3D}=2b_K/3$ is the three-dimensional
shape bias \citep{Bakx:2023EFT,Maion:2024}.
We apply the same projection factor of $3/2$ to each parity-odd
bias $b_-^{(\lambda)}$, so that each $B_\lambda$ enters the projected
spectrum as $(9/4)B_\lambda$. We thus obtain
\begin{equation}
 \frac{D_*}{A_{\rm gauge}}=
 -\frac{9(B_1+2B_2)}{5\pi^2}
 \int_0^\infty\!k^2dk\,j_1(kr_*)P_\phi(k).
 \label{eq:gauge-conversion}
\end{equation}
With the best-fit $b_K$, this gives
$D_*/A_{\rm gauge}=-2.46\times10^{-11}$.


\begin{deluxetable}{lcrrrr}[tb]
 \tablecaption{Fits to the Parity-odd II Multipoles $\Xi^-_\ell$\label{tab:odd-fits}}
 \tablewidth{\columnwidth}
 \tabletypesize{\footnotesize}
 \tablehead{
 \colhead{Amplitude} & \colhead{$\ell$} &
 \colhead{$\chi^2_{\min}$} & \colhead{$\nu$} &
 \colhead{$\chi^2_{\min}/\nu$} & \colhead{Best fit $\pm1\sigma$}
 }
 \startdata
 $10^5D_*$ & 1 & 2.46 & 7 & 0.352 & $2.76\pm6.17$\\
 & 1, 3 & 7.63 & 15 & 0.508 & $3.63\pm6.07$\\[3pt]
 $10^{-5}A_{\rm gauge}$ & 1 & 5.77 & 7 & 0.825 & $0.25\pm1.86$\\
 & 1, 3 & 11.00 & 15 & 0.733 & $-0.14\pm1.82$
 \enddata
 \tablecomments{We fit one amplitude in each case: $D_*$ from
 galaxy orientations (Figure~\ref{fig:lrg_odd}) or $A_{\rm gauge}$
 from measured ellipticities at fixed $b_K$ (open symbols in
 Figure~\ref{fig:a_gauge}). }
\end{deluxetable}


\begin{figure}[tb]
 \centering
 \includegraphics[width=.90\columnwidth]{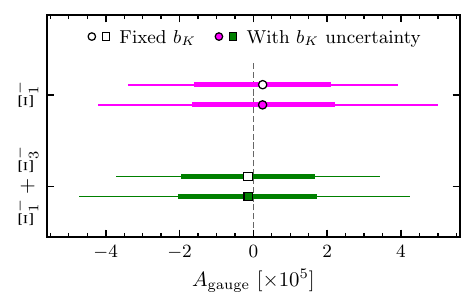}
 \caption{Constraints on $A_{\rm gauge}$ from measured
 ellipticities using the dipole alone (circles) or the dipole
 and octupole together (squares). Open symbols show best fits
 at fixed $b_K$; filled symbols show posterior medians after
 propagating its uncertainty. Thick and thin bars show the
 68\% and 95\% posterior intervals, respectively. We assume the
 halo bias relation applies to galaxies and neglect its
 calibration uncertainty.}
 \label{fig:a_gauge}
\end{figure}

Figure~\ref{fig:a_gauge} compares dipole-only and joint
dipole--octupole constraints on $A_{\rm gauge}$ with and without
uncertainty in $b_K$. At fixed $b_K$, the octupole reduces the
$1\sigma$ uncertainty in $A_{\rm gauge}$ by only $2.4\%$.
We propagate the $D_*$ and $b_K$ posteriors independently through
Eq.~\eqref{eq:gauge-conversion}, adopting a flat prior on $D_*$
rather than on $A_{\rm gauge}$. The joint fit gives a posterior
median of $A_{\rm gauge}=-0.14\times10^5$, with
\mbox{$-4.71<A_{\rm gauge}/10^5<4.25$} (95\% C.~L.).
To test the extrapolation beyond the scales of the halo
fits \citep{Kurita:2026PV}, we repeat the joint fit at fixed
$b_K$. Truncating the model at $k_{\max}=0.06\,h\,{\rm Mpc}^{-1}$
or fitting only $r\geq50\,h^{-1}{\rm Mpc}$ gives
$A_{\rm gauge}=(-0.13\pm1.82)\times10^5$ and
$(0.38\pm1.85)\times10^5$, respectively. Both tests retain
the halo bias relation and helicity ratio $R$.
The negligible change with the $k_{\max}$ cut suggests that our
constraint on $A_{\rm gauge}$ is insensitive to this extrapolation
at the current precision.

\section{Conclusions and discussion}
\label{sec:conclusions}

We tested cosmic parity using intrinsic shape correlations of DESI DR1
LRGs at $0.4\leq z<1.1$, with projected orientations from the DESI Legacy
Imaging Surveys DR9. Spectroscopic redshifts allowed us to retain the
sign of the line-of-sight separation when measuring the dipole and octupole of the
antisymmetric II correlation $\Xi^-=\xi^{+\times}-\xi^{\times+}$.
While both multipoles are positive in most radial bins
(Figure~\ref{fig:lrg_odd}), they are jointly consistent with zero
($\chi^2_{\rm null}=7.98$ for 16 measurements), providing no evidence
for parity violation. A uniform position-angle offset cancels in
$\Xi^-$ for each pair.
We detect no such offset: $\Xi^+_{4,4}$ and the
two GI multipoles of $\xi^{\mathrm{g}\times}$ (Appendix~\ref{app:gi-nulls})
are all consistent with zero.

The dipole and octupole probe different linear combinations of
$\mathcal P_1^-(k)$ and $\mathcal P_2^-(k)$, the power differences
between opposite helicities of the three-dimensional galaxy shape field
(Section~\ref{sec:pv-helicity}).
The dipole dominates the joint fit of the $U(1)$ trispectrum model, while the two contributions nearly cancel in the octupole.
Fitting the predicted power law to the correlations measured from
galaxy orientations alone yields a dipole amplitude of
\mbox{$D_*=(3.63\pm6.07)\times10^{-5}$}
at $100\,h^{-1}{\rm Mpc}$.
Using measured ellipticities and accounting for uncertainty in
the linear shape bias, we find
\mbox{$-4.71<A_{\rm gauge}/10^5<4.25$} (95\% C.~L.).
This constraint on the trispectrum amplitude is preliminary
because it assumes that galaxies follow the bias relation calibrated
on simulated halos.
Other sources, including
chiral primordial GWs, require distinct response models
\citep{Sorbo:2011,Schmidt:2014Fossil,Biagetti:2020,Okumura:2024PV}.

Larger spectroscopic samples could establish
whether the predominantly positive values of the dipole and octupole
in DESI DR1 reflect a weak parity-violating signal.
The same surveys could also probe the three-dimensional
shapes of galaxy multiplets. Their projected orientations trace the
large-scale tidal field \citep{Lamman:2024Multiplets}, and
\citet{Lamman:2026Multiplets} measured the autocorrelation of their
projected shapes in DESI DR2. In simulations, \citet{Akitsu:2023a} used
three-dimensional halo shapes to measure quadratic shape biases.
For observed multiplets, we could construct analogous shape tensors
from the spectroscopic positions of member galaxies. Interpreting the
correlations between these tensors would require modeling redshift-space
distortions in the inferred shapes. This approach would extend the
parity test to the line-of-sight components lost in projection.

\section*{Acknowledgments}
T.O. acknowledges support from the Taiwan National Science and Technology Council under grant No. NSTC 114-2112-M-001-004- and No. NSTC 115-2112-M-001-059-MY3, and the Academia Sinica Investigator Project grant No. AS-IV-114-M03 for the period of 2025–2029. 
This work was supported in part by the Deutsche Forschungsgemeinschaft (DFG, German Research Foundation) under Germany's Excellence Strategy - EXC-2094/2 - 390783311. 
This work is also supported in part by JSPS KAKENHI No.~JP24K00624.
We used GPT-6 to improve the analysis code, prepare the figures,
and check the grammar of the manuscript. The authors take full
responsibility for all results in this paper.

This research used data obtained with the Dark Energy Spectroscopic Instrument
(DESI). DESI construction and operations is managed by the Lawrence Berkeley
National Laboratory. This material is based upon work supported by the U.S.
Department of Energy, Office of Science, Office of High-Energy Physics, under
Contract No. DE--AC02--05CH11231, and by the National Energy Research
Scientific Computing Center, a DOE Office of Science User Facility under the
same contract. Additional support for DESI was provided by the U.S. National
Science Foundation (NSF), Division of Astronomical Sciences under Contract No.
AST-0950945 to the NSF's National Optical-Infrared Astronomy Research
Laboratory; the Science and Technology Facilities Council of the United
Kingdom; the Gordon and Betty Moore Foundation; the Heising-Simons Foundation;
the French Alternative Energies and Atomic Energy Commission (CEA); the
National Council of Humanities, Science and Technology of Mexico (CONAHCYT);
the Ministry of Science and Innovation of Spain (MICINN), and by the DESI
Member Institutions:
\href{https://www.desi.lbl.gov/collaborating-institutions}{\nolinkurl{www.desi.lbl.gov/collaborating-institutions}}.
The DESI collaboration is honored to be permitted to conduct scientific
research on I'oligam Du'ag (Kitt Peak), a mountain with particular
significance to the Tohono O'odham Nation. Any opinions, findings, and
conclusions or recommendations expressed in this material are those of the
author(s) and do not necessarily reflect the views of the U.S. National
Science Foundation, the U.S. Department of Energy, or any of the listed
funding agencies.

\appendix
\restartappendixnumbering
\renewcommand{\theHfigure}{\thesection.\arabic{figure}}

\section{GI null tests for position-angle offsets}
\label{app:gi-nulls}

We use the $\times$ component of the galaxy density--shape (GI)
correlation as an additional null test for a uniform position-angle
offset (Section~\ref{sec:results_null}). Since only one galaxy in a GI
pair needs a measured shape, we can use the full parent sample to
trace the density field. For equal radial bin widths, we therefore
expect smaller statistical errors for both GI multipoles than for
the II multipole $\Xi^+_{4,4}$.

For a pair with separation $\vecr=\vx_2-\vx_1$, the GI correlations are
\begin{equation}
 \xi^{\mathrm{g}a}(\vecr)
   =\langle\delta_{\mathrm g}(\vx_1)\gamma_a(\vx_2;\vx_1)\rangle,
 \label{eq:gi-pair}
\end{equation}
where $\delta_{\mathrm g}$ is the galaxy density contrast and
$a\in\{+,\times\}$ labels the shape component in the pair frame
(Eq.~\eqref{eq:pv-basis}).
Standard IA analyses use $\xi^{\mathrm{g}+}$
\citep{Okumura:2020}. The cross component
$\xi^{\mathrm{g}\times}$ is commonly used as a null test
\citep{Okumura:2009GI,Singh:2016,Tonegawa:2018,KuritaTakada:2023}.
Reflection in the plane containing $\vecr$
and the LOS leaves $\delta_{\mathrm g}$ unchanged but reverses
$\gamma_\times$. Thus $\xi^{\mathrm{g}\times}$ vanishes for a
statistically isotropic, parity-invariant galaxy population if the
sample selection respects this reflection
\citep{Schneider:2003,Okumura:2009GI}.

For a statistically isotropic three-dimensional shape field,
the GI cross component vanishes even if parity is violated.
To see why, we use the conventions of
Section~\ref{sec:pv-hankel} with $X=\delta_{\mathrm g}$, $Y\in\{E,B\}$,
and $m=2$ \citep{Kurita:2022,Okumura:2024RSD,Okumura:2026IA}:
\begin{equation}
 \xi^{\mathrm{g}+}_{\ell,2}(r)
   =\mathcal H^{-1}_\ell\!\left[P^{\mathrm{gE}}_{\ell,2}(k)\right],\qquad
 \xi^{\mathrm{g}\times}_{\ell,2}(r)
   =\mathcal H^{-1}_\ell\!\left[P^{\mathrm{gB}}_{\ell,2}(k)\right].
 \label{eq:pv-multipoles-gi}
\end{equation}
Statistical isotropy fixes the
angular dependence of the three-dimensional density--shape cross-spectrum
\citep{Kurita:2022},
\begin{equation}
 \langle \delta_{\mathrm g}(\vk)S_{ij}^*(\vk')\rangle
 =(2\pi)^3\delta_D(\vk-\vk')\,\mathcal{P}^{\mathrm{g}S}(k)
 \left(\hat k_i\hat k_j-\frac13\delta_{ij}\right),
 \label{eq:gB_stronger_null}
\end{equation}
where $\mathcal{P}^{\mathrm{g}S}(k)$ is the scalar amplitude.
For $k_\perp>0$, choosing the first sky axis along $\vk_\perp$ gives
$\hat k_2=0$ and $B=2S_{12}$
(Eqs.~\eqref{eq:fourier-eb} and \eqref{eq:screen_projection}).
The $12$ component of Eq.~\eqref{eq:gB_stronger_null} then gives
$P^{\mathrm{gB}}=0$ and hence $\xi^{\mathrm{g}\times}_{\ell,2}=0$
even when unequal helicity powers generate a nonzero $\Xi^-$.
This argument also holds for nonlinear
alignments and non-Gaussian fields.

A uniform position-angle offset $\alpha$ multiplies
$\xi^{\mathrm{g}+}+i\xi^{\mathrm{g}\times}$ by $e^{2i\alpha}$
(Section~\ref{sec:pv-nulls}), giving
\begin{equation}
 \xi^{\mathrm{g}\times,\mathrm{obs}}(\vecr)
    =\cos(2\alpha)\xi^{\mathrm{g}\times}(\vecr)+\sin(2\alpha)\xi^{\mathrm{g}+}(\vecr).
 \label{eq:gi-rotation}
\end{equation}
The same offset thus mixes $\xi^{\mathrm{g}+}$ into
$\xi^{\mathrm{g}\times}$ with coefficient $\sin(2\alpha)$ and
$\xi^-$ into $\Xi^+$ with coefficient $\sin(4\alpha)$
(Eq.~\eqref{eq:pv-rotation}).

We cross-correlate the parent sample $D$ with the shape sample
of Section~\ref{sec:shape-sample}. The density and shape random catalogs,
$R_{\rm d}$ and $R_{\rm s}$, use the same points but different weights:
$w_{\rm c}w_{\rm FKP}$ for $D$ and $R_{\rm d}$, and $w_{\rm c}$ alone
for the shape sample and $R_{\rm s}$.
In the FKP factor
$w_{\rm FKP}=(1+n_x P_0)^{-1}$ (\texttt{WEIGHT\_FKP}), $n_x$ is the expected
number density of observed galaxies at a given redshift and number of
overlapping DESI tiles, and $P_0=10^4\,h^{-3}\,\mathrm{Mpc}^3$ for LRGs
\citep{Feldman:1994FKP,DESI:2025Samples}.

In each Galactic Cap, we estimate the GI cross component from
weighted pair counts in bins of $(r,|\mu_{\vecr}|)$
\citep{Mandelbaum:2006IA,OkumuraTaruya:2023,Okumura:2026IA}:
\begin{equation}
 \xi^{\mathrm{g}\times}(r,\mu_{\vecr})
   =\frac{S^\times(D-R_{\rm d})}{R_{\rm s}R_{\rm d}}.
 \label{eq:gi-estimator}
\end{equation}
Here $S^\times D$ sums $w_iw_j\gamma_{\times,i}$ over shape--density pairs
$(i,j)$, and $S^\times R_{\rm d}$ uses random points in place of the density tracers.
The denominator counts random pairs with the corresponding shape
and density weights. We normalize each GI count by the product of the two catalog weight sums.
We use $\Delta\log_{10}r=0.1$ and project onto the
$(\ell,m)=(2,2)$ and $(4,2)$ multipoles using Eq.~\eqref{eq:pv-odd-proj}.
The $\mu_{\vecr}$ bins, jackknife regions, and inverse-variance
weighting are the same as in Section~\ref{sec:estimators}.

\begin{figure}[tb]
 \centering
 \includegraphics[width=.444\textwidth]{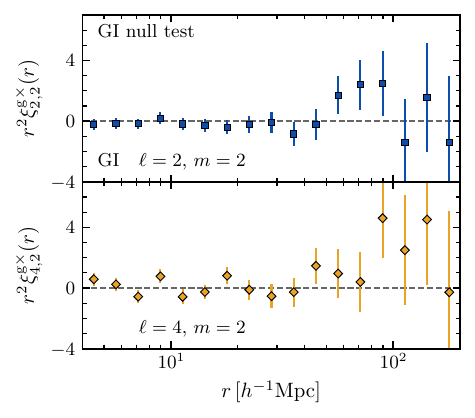}
 \caption{GI null test for a uniform position-angle offset in
 DESI DR1 LRGs. The upper and lower panels show the quadrupole and
 hexadecapole of $\xi^{\mathrm{g}\times}$, respectively, in the
 $m=2$ associated Legendre basis.
 Error bars show $1\sigma$ jackknife uncertainties.}
 \label{fig:gi-null}
\end{figure}

Figure~\ref{fig:gi-null} shows
$\xi^{\mathrm{g}\times}_{2,2}$ and $\xi^{\mathrm{g}\times}_{4,2}$,
each in 17 radial bins.
For the two GI multipoles together, we obtain
$\chi^2_{\rm null}=25.12$ for $\nu=34$
($\chi^2_{\rm null}/\nu=0.739$). The GI and II measurements share the
same shapes, so our joint test with $\Xi^+_{4,4}$ includes their
jackknife cross-covariance (Eq.~\eqref{eq:chi2}).
We find $\chi^2_{\rm null}=35.73$ for $\nu=42$
($\chi^2_{\rm null}/\nu=0.851$). Neither test shows evidence for a
uniform position-angle offset.

\bibliography{ms.bbl}
\end{document}